\def\arxivversion{}
\ifdefined\arxivversion
\documentclass[sigconf,nonacm]{acmart}
\else
\documentclass[sigconf,review]{acmart}
\acmConference[KDD '27]{The 33rd ACM SIGKDD Conference on Knowledge Discovery and Data Mining}{August 1--5, 2027}{San Jose, CA, USA}
\acmYear{2027}
\fi
\renewcommand\footnotetextcopyrightpermission[1]{}

\usepackage{graphicx}
\usepackage{booktabs}
\usepackage{array}
\usepackage{mathtools}
\usepackage[capitalize,noabbrev]{cleveref}
\usepackage{xcolor}


\begin{document}

\title[AlphaCheck: What Standard Evaluations Miss in LLM-Based Alpha Mining]{AlphaCheck: What Standard Evaluations Miss\\ in LLM-Based Alpha Mining}

\author{Zhao (Joe) Wang}
\ifdefined\arxivversion
\affiliation{%
  \institution{\raisebox{-1.2ex}{\includegraphics[height=4.4ex]{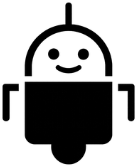}}\hspace{0.4em}\href{https://www.sail-lab.ai}{Sail Lab Co., Ltd.}, Tokyo, Japan}
  \country{}}
\else
\affiliation{%
  \institution{Sail Lab Co., Ltd.}
  \city{Tokyo}
  \country{Japan}}
\fi
\email{joe@sail-lab.ai}
\ifdefined\arxivversion
\renewcommand{\shortauthors}{\href{https://www.sail-lab.ai}{\raisebox{-0.9ex}{\includegraphics[height=3.8ex]{sail_logo.png}}\hspace{0.4em}Sail Lab Co., Ltd.}}
\fi

\begin{abstract}
Alpha mining with a large language model (LLM) is judged today by a few numbers from one run on one test period: the information coefficient of the mined factors and the return and drawdown of a portfolio built on them.
We ask what these numbers leave out, and release AlphaCheck, a toolkit that audits a mining result for it.
We re-evaluate three published search frameworks against a naive loop that calls the same model with a comparable budget, with six models of two families (four in the main analyses) and three older ones in one test, one evaluator for all methods (two further ones as a check) and 3 to 10 runs per configuration.
The re-evaluation gives five findings:
(1) the noise between runs and between orderings of the same factors is as large as the reported gains;
(2) search brings no consistent gain after the first 15 of 300 model calls;
(3) with a framework the result depends less on the model;
(4) a framework constrains which expressions are written, so its pools look alike for every model;
(5) the best configuration on the test period is among the worst in the 16 months after it.
None of these findings can be seen in the standard metrics of a single run.
We therefore turn each finding into one of the eight checks of AlphaCheck, which audits any method that returns expressions or factor values.
On a public pool that we did not produce, the Alpha158 factors of Qlib, it shows a test IC between 1.6 and 5.0 that depends only on the order of the factors in the file.
\end{abstract}



\begin{teaserfigure}
\centering
\includegraphics[width=\textwidth]{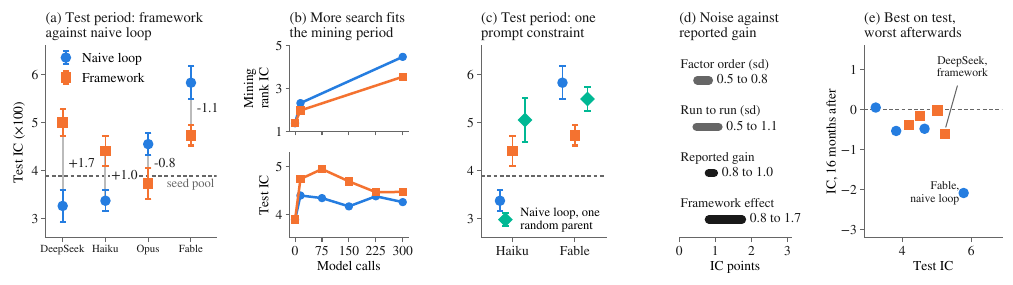}
\Description{Five small plots of the main results on CSI300.}
\caption{Findings of this paper: what one run on one test period does not show. \mdseries (CSI300, IC $\times$ 100, mean over runs; bars: standard error.)
{\bfseries (a) A framework helps the weaker models, has no stable effect on the stronger ones, and can even lower the strongest.} AlphaPROBE minus a naive loop with the same model and budget; the two negative differences are never positive but their size depends on the evaluator, from zero to $-1.75$ points (\cref{app:evaluators}), and for two later DeepSeek models (not drawn) the difference is within noise.
{\bfseries (b) More search fits the mining period, not the test period.} Rank IC of a pool factor on the mining period (top) and test IC of the pool (bottom) along the 300 model calls.
{\bfseries (c) One prompt constraint does what the framework does.} Refining one randomly chosen factor lifts Haiku 5.5 as much as the whole framework.
{\bfseries (d) Reported gains are no larger than the noise.} Standard deviation of the test IC over factor orders and over runs, next to the gain that AlphaPROBE reports and the effects of (a).
{\bfseries (e) The best configuration on the test period is the worst afterwards.} The eight configurations of (a) on the test period and on the 16 months after it.}
\label{fig:teaser}
\end{teaserfigure}

\maketitle

\section{Introduction}
\begingroup\renewcommand\thefootnote{}\footnotetext{Code and data: \url{https://github.com/Sail-Lab-AI/alpha-check}}\endgroup

A formulaic alpha factor is a short expression over price and volume data, such as the correlation between closing price and volume over the past ten days, whose value is used to rank stocks by expected return.
Searching for such expressions was first automated with genetic programming and reinforcement learning \citep{yu2023alphagen}, and more recently with LLMs.
A typical LLM method wraps the model in a hand-designed search: a tree or graph of earlier factors, a rule for choosing which factor to refine, retrieval of similar factors, and several agents with different roles \citep{shi2025alphajungle,tang2025alphaagent,guo2026alphaprobe,han2026quantaalpha,liu2026cogalpha}.
Each paper reports that its mechanism raises the information coefficient (IC) of the combined signal over the previous ones.

\begin{table*}[t]
\caption{How LLM-based alpha-mining papers evaluate their method, read from the experiment sections of the papers. \emph{Plain baseline}: a baseline in which the same LLM proposes factors without the framework. \emph{Matched}: the amount of search or the budget of this baseline is matched to the method. \emph{Runs}: what the main results are computed from. ``--'' means not applicable.}
\label{tab:related}
\centering
\small
\setlength{\tabcolsep}{4pt}
\begin{tabular}{llllccl}
\toprule
Paper & What it adds to the LLM & LLM & Horizon & Plain baseline & Matched & Runs \\
\midrule
Alpha Jungle & Monte Carlo tree search & GPT-4.1 & 10 days & yes & yes & one \\
AlphaAgent & originality and complexity rules & GPT-3.5-turbo & 1 day & other LLM & no & best of 20 trials \\
AlphaPROBE & factor graph, Bayesian retrieval & DeepSeek V3.1 & 20 days & no & -- & one \\
QuantaAlpha & trajectory mutation and crossover & five LLMs & 1 day & no & -- & one \\
CogAlpha & evolution of code-form factors & gpt-oss-120b & 10 days & yes & no & one \\
Hubble & operator language, sandbox & Nemotron 120B & not stated & no baselines & -- & one \\
AlphaPareto & multi-objective RL, LLM encoder & Qwen3-Emb.-4B & 20 days & no & -- & 5 seeds \\
AlphaPilot & RL-trained tool-using agent & Qwen3-4B & 1 day & yes & not stated & 3 runs \\
\midrule
This study & nothing (controlled study) & nine LLMs & 20 days & yes & yes & 3 to 10 runs \\
\bottomrule
\end{tabular}
\end{table*}

Such a mechanism does two things.
It constrains each call: what the model sees and what it is asked to write.
And it spends a budget of calls on optimizing a score measured on historical data.
Neither is certain to help: the constraints were designed around the weaknesses of the models of their time, which a later model may not have, and repeated optimization on noisy historical returns can fit the mining period without improving what happens after it.
How the outcome depends on the \emph{mechanism}, the \emph{model} and the \emph{amount of search} is not known, because published comparisons vary none of the three in a controlled way: few include a baseline that gives the same model the same budget and no framework, most results come from one run, and the final number depends on evaluation choices whose variability is not reported (\cref{tab:related}).
For example, under the evaluator of AlphaPROBE the 158 public factors of Qlib's Alpha158 \citep{yang2020qlib} have a test IC of 1.56 in the order of their file and between 2.56 and 5.03 in 20 random orders, with no factor added, removed or changed (\cref{app:evaluators}).
A reported gain can therefore come from the framework, from the model, or from noise.
We re-evaluate these methods under controlled conditions and turn what we find into AlphaCheck, a toolkit of eight checks that takes the factor pools of any method, makes no model call and returns one audit report; each check is derived from one finding (\cref{fig:overview}).

We make three contributions.

\textbf{Contribution 1: a re-evaluation.}
We take the official code of three frameworks, AlphaPROBE \citep{guo2026alphaprobe}, QuantaAlpha \citep{han2026quantaalpha} and AlphaAgent \citep{tang2025alphaagent}, and a naive loop without any search machinery, and run all four with six models: DeepSeek V3.1, which the AlphaPROBE paper uses, two later DeepSeek models, and three Claude models of different strength. The analyses use DeepSeek V3.1 and the three Claude models, and one test adds three older ones.
All runs share the data, the target, a budget of about 300 model calls (fewer for QuantaAlpha) and the evaluator, and we run every configuration 3 to 10 times.
We vary one thing at a time (\cref{fig:overview}).

\textbf{Contribution 2: five findings} on CSI300 (\cref{fig:teaser,fig:overview}).
The last two say why the question of which configuration wins has no stable answer.
\emph{(1) The evaluation noise is as large as reported gains:} between runs of one configuration the test IC has a standard deviation of 0.5 to 1.1 points, which remains under two other evaluators, and under the evaluator of AlphaPROBE the order of the factors in the pool file alone moves it by 0.5 to 0.8 points.
\emph{(2) Search after the first 15 calls brings no consistent gain out of sample:} the fit to the mining period rises throughout, while the pool after 300 calls differs from that after 15 by $-0.14$ IC points on the test period and $+0.08$ after it.
\emph{(3) With a framework the result depends less on the model, mostly through one model:} the standard deviation between models is 1.2 points without AlphaPROBE and 0.5 with it (1.2 against 0.4 in the 16 months after); without Fable 5.2, whose naive loop is the best configuration on the test period and the worst after it, the difference is not significant on the test period and has the other sign after it. Without a baseline that runs the same model alone, an evaluation cannot tell this from a gain of the framework.
\emph{(4) A framework constrains what is written:} the pools of the framework look alike for all models, those of the naive loop differ by model, and restricting each call to one randomly chosen parent factor has the same effect on the weak model as the framework. The IC of the combined signal shows none of this; it takes the single factors.
\emph{(5) Which side wins is decided by the period:} on the test period AlphaPROBE helps the two weaker models, the one it was built with and the smallest current one, under all three evaluators of \cref{app:evaluators}, and has no stable effect on the stronger ones: the two strongest Claude models are below the naive loop under the evaluator of AlphaPROBE, level with it under a second one and below it or level under a third, and for two later DeepSeek models the difference is within noise; on the 16 months after it, which include the months after the training cutoff of the three later models, the naive loop with the strongest model is the worst of these configurations and no configuration has an IC that differs from zero.
Our reading is that a search framework mainly narrows what the model writes, which does not reduce the risk of the period.

\textbf{Contribution 3: an open-source toolkit.}
None of these findings can be read from the IC, return and drawdown of a single run, which is what method papers report.
Each came from a check that needs no new idea, only to be run: a reference without model calls, a matched naive baseline, repeated runs, a score that does not depend on file order, the pool along the search, a later period, the single factors, and the cost.
AlphaCheck (\cref{sec:toolkit}) runs these checks on the expressions or the factor values of any method, so that the next framework can be tested as we tested these three.

\section{Related Work}

\paragraph{Methods.}
AlphaGen \citep{yu2023alphagen} and AlphaForge \citep{shi2024alphaforge} search expressions without prior knowledge of finance; Alpha-GPT \citep{wang2023alphagpt} and RD-Agent(Q) \citep{li2025rdagentq} bring it in with an LLM.
Later work keeps the LLM as the generator and adds structure around it: Monte Carlo tree search against inefficient search \citep{shi2025alphajungle}, originality and complexity rules against factors that resemble known ones \citep{tang2025alphaagent}, a factor graph with a Bayesian retriever for a global view of the pool \citep{guo2026alphaprobe}, mutation and crossover of whole runs to reuse what earlier rounds learned \citep{han2026quantaalpha}, and factors written as code or in a sandboxed operator language for expressiveness and safety \citep{liu2026cogalpha,shi2026hubble}.
A further group trains with reinforcement learning \citep{zhao2026alphapareto,jiang2026alphapilot,jiang2025alphar1}.

\paragraph{Shared components.}
The frameworks are assembled from a small set of components (\cref{tab:components} in the appendix).
Nine of ten papers control the diversity of the generated factors, nine put a memory of the search into the prompt, and eight return backtest metrics to the model between rounds.
An explicit rule for choosing which existing factor to refine, such as tree search or a Bayesian retriever, is the least common component and the contribution of the most recent papers.
The evidence that a component helps is in most papers an ablation from a single run: of the ten papers, one reports a standard deviation over seeds for its ablation, and two have no ablation on IC.
Because the components are shared, we test components as well as frameworks (\cref{sec:protocol}).

\paragraph{How the methods are evaluated.}
\Cref{tab:related} lists how eight of these papers test their additions.
Three include a baseline in which the same LLM proposes factors without the framework, and only Alpha Jungle matches the amount of search between this baseline and its method.
AlphaAgent uses a different LLM from its LLM baseline in the main table, and QuantaAlpha runs itself and two baseline frameworks with five LLMs but has no baseline without a framework.
Two papers report variation over repeated runs.
A naive loop with the same model and the same number of calls, repeated runs, and one evaluator are the three things we add to the comparison.

\paragraph{Benchmarks of alpha mining.}
AlphaEval scores the set of alphas that a mining method returns on five dimensions without a backtest \citep{ding2026alphaeval}, and AlphaBench tests LLMs on generating, judging and searching factors \citep{luo2026alphabench}.
FactorBench runs nine mining methods on five markets with three seeds and follows their factors from single factor to pool to portfolio; it reports that no paradigm dominates \citep{wang2026factorbench}.
It gives its three LLM frameworks one LLM, the budgets of their releases and one test split, and has no run of the model without a framework.
These benchmarks answer how good a pool is; AlphaCheck asks whether a reported score can be trusted and where a gain comes from.

\paragraph{Audits.}
QBX records every step of a mining agent through a typed interface and compares it with free-form code at a matched token budget on limit-order-book data \citep{bai2026qbx}; it audits the process of one agent, where we audit the results of published frameworks against the model alone.
EverMine asks whether the capabilities that a self-evolving agent accumulates help its later research and finds no consistent gain over 18 trajectories \citep{li2026evermine}; it varies what the agent has learned, not the framework or the model.
He re-examines the records of one preserved project and shows that its reported architectural advantage rests on metric definitions that cannot be compared \citep{he2026auditing}, a case study without new mining runs.
Outside alpha mining, FINSABER re-tests LLM trading agents over two decades and more than one hundred stocks and finds that reported advantages deteriorate \citep{li2026finsaber}; others study strategy discovery under leakage control \citep{gencay2026honest,gencay2026inloop} and look-ahead bias when an LLM forecasts directly \citep{benhenda2026lookaheadbench,gao2025lookahead,lopezlira2025memorization,roy2026memguardalpha,luo2026alphaqtbench}.
We differ from these audits in two ways: we audit published mining frameworks that later work builds on, not one agent, one project or a trading strategy, and we run the same model without a framework, which none of them does and without which a gain cannot be attributed to the framework, the model or noise.

\section{Re-Evaluation Setup}
\label{sec:protocol}

\subsection{Task and data}

\begin{figure*}[t]
\centering
\includegraphics[width=\textwidth]{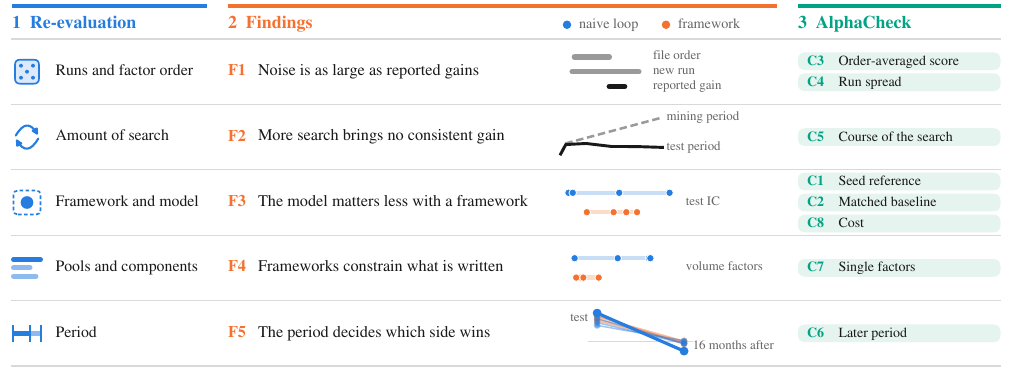}
\Description{Overview table of the three contributions, one row per finding.}
\caption{The three contributions, row by row: what the re-evaluation varies, the finding it gives on CSI300 with the data behind it (one dot or line per model), and the checks of AlphaCheck derived from it (\cref{tab:checks}). F1: ranges in IC points; F2: change from the seed pool; F3: test IC; F4: expressions with volume per pool; F5: IC, with the naive loop with Fable 5.2 drawn thick.}
\label{fig:overview}
\end{figure*}

We follow the setting of AlphaPROBE.
A factor is an expression over daily open, high, low, close, volume and volume-weighted average price.
The target is the return over the next 20 trading days.
The stock pool is the CSI300 index with its historical membership.
We mine factors on 2010--2020; the validation period is January 2021 to June 2022, and the test period is July 2022 to June 2025.
The model receives feedback only from the mining period.

\subsection{Methods}

\paragraph{AlphaPROBE.}
We use the official code with the settings of the paper: a pool of 50 factors, 20 iterations of 15 model calls, and Qwen3-Embedding-4B for retrieval.
Our only changes are a second model backend and logging.

\paragraph{Naive loop.}
The naive loop uses the same code, pool, budget and prompt format for expressions, and removes the graph, the choice of a parent, the trace of ancestors, the topics and the retrieval.
Each call shows the model the ten best factors of the current pool with their IC on the mining period and asks for five new expressions.

\paragraph{Naive loop with one component changed.}
To test the shared components of \cref{tab:components} in one code base, we change the naive loop in one respect at a time.
\emph{No feedback} removes all performance information from the prompt: the call shows ten pool factors chosen at random, without IC values.
The pool itself still admits a new factor only if its IC on the mining period is high enough, so selection on the mining period remains; what is removed is the model's view of it.
\emph{Single parent} narrows the context to one randomly chosen pool factor, which the model is asked to refine, as in frameworks that select a node to expand.
\emph{Memory} adds the last ten rejected expressions with the reason for the rejection.
\emph{Hypothesis first} asks for a market hypothesis in words before the expressions.
We run these variants with the weakest and the strongest Claude model in the naive loop, Haiku 5.5 and Fable 5.2.

\paragraph{Seed pool.}
AlphaPROBE starts from 29 fixed expressions.
We evaluate this starting pool without any model call as a lower reference.

\paragraph{QuantaAlpha and AlphaAgent.}
As a second and third framework we run the official code of QuantaAlpha and of AlphaAgent.
Both use the next-day return as their default target and data after 2020 in their in-loop backtest; we change the target to 20 days and restrict all in-loop data to 2010--2020 so that the test period stays unseen (\cref{app:frameworks}).
QuantaAlpha runs with the settings of its user guide (109 to 164 calls per run); one AlphaAgent run pools six trials of five rounds (277 to 389 calls).
Both return factor values, which we restrict to the index members and score with the same evaluator.

\subsection{Models and budget}

We use six models of two families: DeepSeek V3.1, the model of the AlphaPROBE paper, with the later DeepSeek V4.1 Flash and DeepSeek V4 Pro, and Claude Haiku 5.5, Claude Fable 5.2 and Claude Opus 5.5.
We run every method with all six (\cref{tab:main}). The analyses of RQ1 to RQ5 use DeepSeek V3.1 and the three Claude models, which we call the four models; for the two later DeepSeek models we report the main comparison only.
Every AlphaPROBE and naive-loop run makes up to 300 calls.
Equal calls are not equal cost: an AlphaPROBE run uses more tokens and costs 1.4 to 1.7 times a naive-loop run with the same model (\cref{app:cost}).
Each configuration has at least three runs; the tables give the number, and we use every finished run.

\subsection{One evaluator for all methods}

We score every factor pool with the same code, which reproduces the final evaluation of AlphaPROBE: on each day, the factors whose past rank IC and rank ICIR exceed fixed thresholds are selected, at most 15 of them, and combined by a linear regression fitted on all earlier days. Days on which the selected factors are linearly dependent get the minimum-norm solution (\cref{app:more}).
We report the IC and rank IC of the combined signal on the test period, multiplied by 100.
We also run the backtest described in the AlphaPROBE paper: buy the top 20\% of stocks each day, hold for 20 days, long only, with a round-trip cost of 0.1\%.
The assumptions that the paper leaves open are listed in \cref{app:backtest}.

\subsection{Sources of noise}

We measure two sources.
\emph{Run-to-run} variation is the standard deviation of the test IC over repeated runs of one configuration.
\emph{Order} variation comes from the evaluation: when more than 15 factors pass the thresholds, the official code keeps the first 15 in the order in which the pool was saved.
Far more than 15 usually pass (35 of 50 on an average test day in one AlphaPROBE pool), so the order decides which factors are used.
For each pool we evaluate 20 random orders and report the mean (the \emph{shuffled IC}) and the standard deviation.
The test IC in the saved order is what papers report, and we give it for every method.
The shuffled IC removes the arbitrary choice; we computed it for AlphaPROBE and the naive loop and give it next to the test IC as a check.

\section{Experiments}
\label{sec:experiments}

In the experiments we vary the mechanism around the model, the model and the amount of search, and answer five research questions, one per subsection (\cref{fig:overview}).

{\setlength{\leftmargini}{1.1em}
\begin{itemize}\setlength{\itemsep}{0pt}
  \item \textbf{RQ1 (effect).} With the same model and budget, does a framework beat the naive loop, for old and for current models?
  \item \textbf{RQ2 (search).} What do calls 16 to 300 add to the first 15?
  \item \textbf{RQ3 (pools).} How do pools differ across methods and models?
  \item \textbf{RQ4 (components).} Which shared components change the result, for a weak and for a strong model?
  \item \textbf{RQ5 (reliability).} How large is the noise, and do the effects hold on a second market and after the test period?
\end{itemize}}

\begin{table*}[t]
\caption{CSI300, test period July 2022 to June 2025. IC values are multiplied by 100; $\pm$ is the standard deviation over runs. Test IC and rank IC use the saved factor order; shuffled IC is the mean over 20 random factor orders of each pool, computed for AlphaPROBE and the naive loop. AR is the net annualized return of the backtest, MDD the maximum drawdown and SR the Sharpe ratio. The AlphaPROBE paper reports IC 5.84, AR 7.50\%, MDD 22.25\% and SR 0.44 with DeepSeek V3.1.}
\label{tab:main}
\centering
\small
\begin{tabular}{llccccccc}
\toprule
Method & Model & Runs & Test IC & Rank IC & Shuffled IC & AR (\%) & MDD (\%) & SR \\
\midrule
Seed pool, no calls & -- & 1 & 3.89 & 5.74 & 3.89 & 3.24 & 25.9 & 0.19 \\
\midrule
AlphaPROBE & DeepSeek V3.1 & 3 & 5.00$\pm$0.48 & 6.48 & 4.91$\pm$0.24 & 4.20$\pm$0.55 & 28.7 & 0.23 \\
AlphaPROBE & DeepSeek V4.1 Flash & 3 & 4.73$\pm$0.63 & 5.94 & 4.66$\pm$0.48 & 2.21$\pm$1.46 & 28.8 & 0.12 \\
AlphaPROBE & DeepSeek V4 Pro & 3 & 4.16$\pm$0.16 & 5.24 & 3.97$\pm$0.46 & 2.19$\pm$0.33 & 28.9 & 0.12 \\
AlphaPROBE & Haiku 5.5 & 8 & 4.41$\pm$0.87 & 5.26 & 4.51$\pm$0.54 & 2.81$\pm$1.53 & 27.9 & 0.16 \\
AlphaPROBE & Fable 5.2 & 8 & 4.73$\pm$0.59 & 6.22 & 4.79$\pm$0.43 & 4.31$\pm$1.45 & 23.2 & 0.25 \\
AlphaPROBE & Opus 5.5 & 8 & 3.73$\pm$0.93 & 4.45 & 4.01$\pm$0.47 & 2.05$\pm$2.03 & 27.1 & 0.12 \\
\midrule
QuantaAlpha & DeepSeek V3.1 & 3 & 1.90$\pm$1.46 & 2.86 & -- & 2.07$\pm$1.49 & 25.4 & 0.12 \\
QuantaAlpha & DeepSeek V4.1 Flash & 3 & 3.55$\pm$0.92 & 4.39 & -- & 1.95$\pm$0.71 & 24.2 & 0.11 \\
QuantaAlpha & DeepSeek V4 Pro & 3 & 3.57$\pm$1.23 & 4.98 & -- & 2.87$\pm$2.03 & 24.6 & 0.17 \\
QuantaAlpha & Haiku 5.5 & 3 & 3.52$\pm$1.14 & 4.02 & -- & 2.49$\pm$1.94 & 28.7 & 0.12 \\
QuantaAlpha & Fable 5.2 & 3 & 4.83$\pm$1.33 & 6.27 & -- & 3.69$\pm$1.91 & 21.2 & 0.24 \\
QuantaAlpha & Opus 5.5 & 3 & 4.61$\pm$1.63 & 6.00 & -- & 4.64$\pm$1.88 & 24.8 & 0.26 \\
\midrule
AlphaAgent & DeepSeek V3.1 & 3 & 3.67$\pm$0.77 & 4.87 & -- & 4.12$\pm$1.45 & 27.8 & 0.23 \\
AlphaAgent & DeepSeek V4.1 Flash & 3 & 4.05$\pm$1.89 & 4.39 & -- & 4.35$\pm$2.55 & 26.2 & 0.22 \\
AlphaAgent & DeepSeek V4 Pro & 3 & 4.50$\pm$2.04 & 5.81 & -- & 3.39$\pm$2.76 & 28.2 & 0.17 \\
AlphaAgent & Haiku 5.5 & 3 & 4.10$\pm$0.70 & 5.45 & -- & 3.58$\pm$0.79 & 27.9 & 0.20 \\
AlphaAgent & Fable 5.2 & 3 & 3.57$\pm$0.25 & 4.71 & -- & 2.36$\pm$0.68 & 30.3 & 0.13 \\
AlphaAgent & Opus 5.5 & 3 & 3.67$\pm$0.35 & 4.65 & -- & 2.83$\pm$0.78 & 26.8 & 0.16 \\
\midrule
Naive loop & DeepSeek V3.1 & 5 & 3.27$\pm$0.75 & 4.29 & 3.18$\pm$0.16 & 2.22$\pm$0.73 & 31.1 & 0.12 \\
Naive loop & DeepSeek V4.1 Flash & 3 & 4.96$\pm$0.69 & 6.39 & 4.41$\pm$0.73 & 3.82$\pm$1.24 & 25.7 & 0.22 \\
Naive loop & DeepSeek V4 Pro & 3 & 3.71$\pm$0.71 & 4.89 & 3.48$\pm$0.39 & 3.44$\pm$0.81 & 27.7 & 0.19 \\
Naive loop & Haiku 5.5 & 9 & 3.37$\pm$0.66 & 4.63 & 3.48$\pm$0.53 & 1.38$\pm$1.21 & 31.7 & 0.08 \\
Naive loop & Fable 5.2 & 10 & 5.83$\pm$1.09 & 7.64 & 5.46$\pm$0.69 & 5.61$\pm$2.87 & 24.6 & 0.33 \\
Naive loop & Opus 5.5 & 9 & 4.55$\pm$0.68 & 6.06 & 4.63$\pm$0.45 & 2.84$\pm$1.60 & 27.8 & 0.16 \\
\bottomrule
\end{tabular}
\end{table*}

\subsection{RQ1: do the frameworks help?}

\begin{table}[t]
\caption{AlphaPROBE against the naive loop with the same model: test IC ($\times$ 100), the difference, and Welch's $t$. With Holm's correction over the seven rows no difference has $p < 0.05$ (smallest 0.053); over the four CSI300 rows three do. The last two columns repeat the difference and $t$ on the shuffled IC. For the S\&P 500 the values are rank ICs. Runs: AlphaPROBE / naive loop.}
\label{tab:framework}
\centering
\footnotesize
\setlength{\tabcolsep}{0pt}
\begin{tabular*}{\columnwidth}{@{\extracolsep{\fill}}lccccccc@{}}
\toprule
 & & \multicolumn{4}{c}{Test IC} & \multicolumn{2}{c}{Shuffled} \\
Model & Runs & Fram. & Naive & Diff. & $t$ & Diff. & $t$ \\
\midrule
\multicolumn{8}{l}{\emph{CSI300}} \\
DeepSeek V3.1 & 3 / 5 & 5.00 & 3.27 & $+1.74$ & $+4.0$ & $+1.73$ & $+11.1$ \\
Haiku 5.5 & 8 / 9 & 4.41 & 3.37 & $+1.04$ & $+2.8$ & $+1.03$ & $+4.0$ \\
Fable 5.2 & 8 / 10 & 4.73 & 5.83 & $-1.10$ & $-2.7$ & $-0.67$ & $-2.5$ \\
Opus 5.5 & 8 / 9 & 3.73 & 4.55 & $-0.82$ & $-2.1$ & $-0.62$ & $-2.8$ \\
\midrule
\multicolumn{8}{l}{\emph{S\&P 500 (rank IC)}} \\
Haiku 5.5 & 3 / 3 & $-0.08$ & $-0.26$ & $+0.18$ & $+0.4$ & -- & -- \\
Fable 5.2 & 3 / 3 & $-0.84$ & $-0.22$ & $-0.62$ & $-1.2$ & -- & -- \\
Opus 5.5 & 3 / 3 & 0.44 & 0.54 & $-0.11$ & $-0.2$ & -- & -- \\
\bottomrule
\end{tabular*}
\end{table}

We report all CSI300 results in \cref{tab:main} and compare AlphaPROBE with the naive loop for each model in \cref{tab:framework} (drawn in \cref{fig:results} in the appendix).

\paragraph{On the test period the framework helps the two weaker models; for the two stronger ones its effect is not stable, and it can even lower them.}
With DeepSeek V3.1, the model AlphaPROBE was developed with, the framework is higher than the naive loop by 1.74 points (5.00 against 3.27), and with Haiku 5.5, the smallest current model, by 1.04 points.
Without the framework both models end below the seed pool (3.89).
With Fable 5.2 and Opus 5.5 the sign is reversed: the naive loop is higher by 1.10 and 0.82 points.
The size of this reversal depends on the evaluator. When the 15 factors are chosen by their past rank ICIR and not by their position in the file, the differences of Fable 5.2 and Opus 5.5 are 0.00 and $-0.01$ points, while those of DeepSeek V3.1 and Haiku 5.5 grow to $+2.32$ and $+1.61$; with IC weights they are $-1.75$ and $-0.18$ (\cref{app:evaluators}).
With the two later DeepSeek models the difference is within noise: $-0.23$ points for V4.1 Flash (4.73 against 4.96, $t = -0.4$) and $+0.45$ for V4 Pro (4.16 against 3.71, $t = 1.1$), so within this family only the model the framework was built with gains clearly.

\begin{figure*}[t]
\centering
\includegraphics[width=\textwidth]{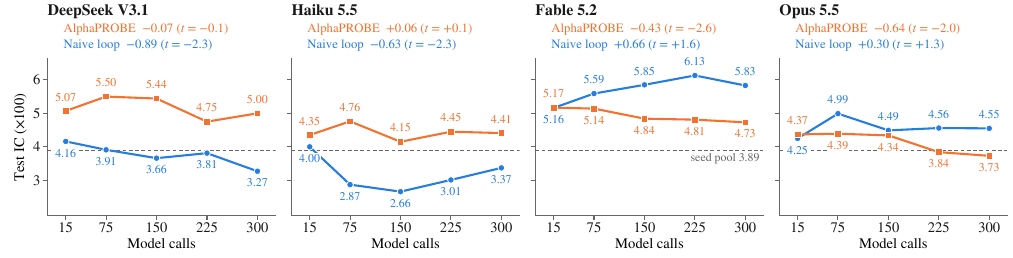}
\Description{Four line plots, one per model, of the test IC of the pool after 15, 75, 150, 225 and 300 model calls, for AlphaPROBE and the naive loop.}
\caption{Test IC ($\times$ 100, saved order) of the pool after 15, 75, 150, 225 and 300 model calls on CSI300, mean over runs, with every value printed at its point. Above each panel: the change from the pool after 15 calls to the pool after 300 calls, mean over runs, with the paired $t$ statistic; the numbers of runs are those of \cref{tab:main}. Dashed line: the seed pool, before any call.}
\label{fig:trajectory}
\end{figure*}

\paragraph{With the framework the result depends less on the model, mostly through Fable 5.2.}
We measure the spread between models by their standard deviation, corrected for the noise of the run means: it is 1.17 points in the naive loop and 0.48 in the framework, and the difference of 0.69 has a 95\% interval of 0.18 to 1.22 when runs are resampled ($p = 0.003$).
On the 16 months after the test period the two values are 1.24 and 0.36 ($p = 0.10$). With three older Claude models added (seven models, \cref{app:more}) they are 0.96 and 0.33 on the test period and 1.08 and 0.34 after it ($p = 0.001$ and 0.04).
The reduction is also there under the two other evaluators of \cref{app:evaluators}: the standard deviation of the four configuration means is 0.97 against 0.25 with the ranked selection and 2.01 against 0.54 with IC weights.
Most of this is one model: the naive loop with Fable 5.2 is the best of these configurations on the test period and the worst after it, and the framework brings it back; without Fable 5.2 the seven-model values are 0.64 and 0.37 on the test period ($p = 0.15$) and 0.24 and 0.50 after it.
This is a statement about models on a given period: when days are resampled as well, the intervals include zero ($p$ between 0.17 and 0.29), and on the S\&P 500, where nothing predicts, the direction is the opposite (\cref{app:period}).
With a bootstrap over blocks of 40 days, which accounts for the shared test period (\cref{app:period}), only the difference for DeepSeek V3.1 has a 95\% interval that excludes zero. On the test period the difference between models is clearer: the effect for the two weaker models exceeds that for the two stronger ones by 2.38 points (interval 0.84 to 3.88).

\paragraph{The other two frameworks.}
QuantaAlpha gives 3.52, 4.83 and 4.61 with Haiku 5.5, Fable 5.2 and Opus 5.5, with a spread between runs of 1.1 to 1.6 points; none of the three differs from the naive loop with the same model ($t$ between $-1.2$ and 0.2).
AlphaAgent gives 4.10, 3.57 and 3.67: above the naive loop by 0.73 points for Haiku 5.5 ($t = 1.6$) and below it by 2.26 and 0.89 for Fable 5.2 and Opus 5.5 ($t = -6.0$ and $-2.9$), the pattern of AlphaPROBE.
With DeepSeek V3.1, V4.1 Flash and V4 Pro, QuantaAlpha gives 1.90, 3.55 and 3.57, below the naive loop for all three (by 1.37, 1.42 and 0.14 points, $t$ between $-2.1$ and $-0.2$), and AlphaAgent gives 3.67, 4.05 and 4.50, within noise of it ($t$ between $-0.8$ and 0.7).
We run both in a changed configuration (\cref{app:frameworks}) with three runs each, so we test the spread between models above with AlphaPROBE only; \cref{app:period} has it for all three.

\subsection{RQ2: where along the search is the gain made or lost?}

AlphaPROBE and the naive loop save the pool after every iteration, so we can score the pools after 15, 75, 150, 225 and 300 calls (\cref{fig:teaser}(b), \cref{fig:trajectory}).

\paragraph{Most of the difference to the seed pool is there after 15 calls.}
After the first iteration, 15 calls and 75 proposed expressions, every configuration is above the seed pool, between 4.00 and 5.17.

We see that the search does work on the mining period: the mean absolute rank IC of a pool factor there is 1.4 in the seed pool, 1.8 to 2.5 after 15 calls and 2.8 to 5.9 after 300 calls.

\paragraph{Inside the framework, 285 further calls bring no gain out of sample.}
For DeepSeek V3.1 and Haiku 5.5 the pool after 300 calls has the test IC of the pool after 15 calls (changes of $-0.07$ and $+0.06$).
For Fable 5.2 and Opus 5.5, the two models that lose against the naive loop in RQ1, it is lower, by 0.43 and 0.64 points.

\paragraph{Alone, the two weaker models end below the seed pool on the test period.}
DeepSeek V3.1 goes from 4.16 to 3.27 and Haiku 5.5 from 4.00 to 3.37.
Only for Fable 5.2, and less clearly for Opus 5.5, does the test IC rise with the search ($+0.66$ and $+0.30$), and neither rise is statistically clear.
We conclude that the search after the first proposals raises the out-of-sample IC in no configuration with certainty; on the test period the framework protects the weak models from a harmful search more than it improves it.

\subsection{RQ3: what is in the pools?}

We describe the final pools in \cref{tab:pools}.

\begin{table}[t]
\caption{Final factor pools on CSI300, mean over pools. Tok.: tokens per expression. Vol.: expressions out of 50 that use volume. Corr.: mean absolute correlation between two factors of a pool. Mining and Test: mean absolute rank IC ($\times$ 100) of a single factor on the mining and on the test period.}
\label{tab:pools}
\centering
\small
\setlength{\tabcolsep}{2pt}
\begin{tabular}{@{}llccccc@{}}
\toprule
Method & Model & Tok. & Vol. & Corr. & Mining & Test \\
\midrule
AlphaPROBE & DeepSeek V3.1 & 10.1 & 30 & 0.24 & 4.25 & 3.85 \\
AlphaPROBE & Haiku 5.5 & 11.9 & 23 & 0.21 & 3.84 & 3.62 \\
AlphaPROBE & Fable 5.2 & 16.9 & 21 & 0.20 & 2.82 & 3.29 \\
AlphaPROBE & Opus 5.5 & 16.5 & 24 & 0.20 & 3.26 & 3.11 \\
\midrule
Naive loop & DeepSeek V3.1 & 11.9 & 37 & 0.23 & 3.92 & 2.29 \\
Naive loop & Haiku 5.5 & 11.1 & 49 & 0.48 & 5.34 & 3.22 \\
Naive loop & Fable 5.2 & 13.9 & 20 & 0.23 & 2.76 & 4.80 \\
Naive loop & Opus 5.5 & 20.2 & 50 & 0.52 & 5.88 & 4.80 \\
\bottomrule
\end{tabular}
\end{table}

\begin{table*}[t]
\caption{The naive loop with one component changed, CSI300. Test IC and shuffled IC are multiplied by 100, $\pm$ is the standard deviation over runs. Tok.: tokens per expression. Factor: mean absolute rank IC ($\times$ 100) of a single factor on the test period. AlphaPROBE is given for reference.}
\label{tab:componentresults}
\centering
\small
\begin{tabular}{lcccccccccc}
\toprule
 & \multicolumn{5}{c}{Haiku 5.5} & \multicolumn{5}{c}{Fable 5.2} \\
\cmidrule(lr){2-6}\cmidrule(lr){7-11}
Method & Runs & Test IC & Shuffled IC & Tok. & Factor & Runs & Test IC & Shuffled IC & Tok. & Factor \\
\midrule
Naive loop & 9 & 3.37$\pm$0.66 & 3.48$\pm$0.53 & 11.1 & 3.22 & 10 & 5.83$\pm$1.09 & 5.46$\pm$0.69 & 13.9 & 4.80 \\
\midrule
\quad no feedback & 3 & 3.59$\pm$0.75 & 4.09$\pm$0.14 & 10.2 & 3.25 & 3 & 5.47$\pm$0.24 & 5.07$\pm$0.11 & 13.6 & 5.65 \\
\quad single parent & 3 & 5.05$\pm$0.78 & 5.45$\pm$0.15 & 18.1 & 5.29 & 3 & 5.49$\pm$0.44 & 5.25$\pm$0.44 & 21.4 & 6.01 \\
\quad with memory & 3 & 3.15$\pm$0.66 & 3.17$\pm$0.16 & 9.6 & 3.34 & 3 & 4.27$\pm$1.41 & 4.78$\pm$0.36 & 15.5 & 4.31 \\
\quad hypothesis first & 3 & 3.31$\pm$0.74 & 3.74$\pm$0.27 & 10.0 & 3.23 & 3 & 4.97$\pm$0.72 & 5.25$\pm$0.53 & 13.7 & 4.71 \\
\midrule
AlphaPROBE & 8 & 4.41$\pm$0.87 & 4.51$\pm$0.54 & 11.9 & 3.62 & 8 & 4.73$\pm$0.59 & 4.79$\pm$0.43 & 16.9 & 3.29 \\
\bottomrule
\end{tabular}
\end{table*}

\paragraph{The framework produces one kind of pool.}
We find that with all four models the pools of AlphaPROBE have 21 to 30 expressions with volume, a correlation between factors of 0.20 to 0.24, and single factors with a rank IC of 3.1 to 3.9 on the test period.

\paragraph{Without it, the pool shows what the model does by default.}
Haiku 5.5 and Opus 5.5 fill the pool with volume factors (49 and 50 of 50) that are correlated with each other (0.48 and 0.52) and have the highest rank IC on the mining period (5.3 and 5.9): they follow the feedback.
For Haiku 5.5 these factors lose 40\% of their rank IC on the test period (3.22), for Opus 5.5 18\% (4.80).
Fable 5.2 behaves differently from all three: its pools are as mixed and as little correlated as those of the framework (20 with volume, correlation 0.23), its factors have the lowest rank IC on the mining period (2.76) and, with those of Opus 5.5, the highest on the test period (4.80).

\paragraph{Reading.}
We note that redundancy does not separate good from bad pools: those of Opus 5.5 are as redundant as those of Haiku 5.5 and keep most of their strength.
What separates them is how well the single factors hold up after the mining period, and that differs between models far more without the framework (2.29 to 4.80) than inside it (3.11 to 3.85).

\subsection{RQ4: which shared components change the result?}

\paragraph{Feedback.}
We remove every IC value from the prompt and show random pool factors in place of the best ones; this does not lower the result of Haiku 5.5 (\cref{tab:componentresults}): the test IC changes by $+0.22$ points, and the shuffled IC is higher by 0.60 points ($t = 3.1$).
For Fable 5.2 the test IC is lower by 0.36 points (0.38 on the shuffled IC), inside the spread between runs.
Eight of the ten papers in \cref{tab:components} return backtest metrics to the model; in this test the model's view of the metrics does not help the weak model, and helps the strong one by a few tenths of a point at most.

\paragraph{Single parent.}
When we ask the model to refine one pool factor, Haiku 5.5 rises from 3.37 to 5.05 ($t = 3.3$; shuffled IC from 3.48 to 5.45), which is at least the level it reaches inside AlphaPROBE (4.41).
The parent is chosen at random, so the gain does not need a rule for which factor to refine, the component that the most recent papers present as their contribution.
For Fable 5.2 the combined test IC does not rise (5.49 against 5.83).

\paragraph{Memory and hypothesis.}
We find that a list of rejected expressions and a hypothesis in words before the formula do not help either model.
For Fable 5.2 the memory variant is lower than the unchanged loop (4.27 against 5.83).

\subsection{RQ5: how reliable are these comparisons?}

\paragraph{Noise of the evaluation.}
When we reorder the factors of a fixed pool, the test IC moves with a standard deviation of 0.5 to 0.8 points (\cref{fig:teaser}(d), \cref{tab:noise}).
The variation between runs is 0.5 to 1.1 points in the saved order and falls to 0.2 to 0.7 points when each run is averaged over orders, so a large part of what looks like run-to-run variation is produced by the evaluation step and not by the search.
Both are of the size of the gains reported for this setting: on CSI300 the AlphaPROBE paper reports an IC of 5.84 against 5.02 for the best baseline and 4.88 for the best LLM baseline, a gain of 0.8 to 1.0 points, without a standard deviation.

\paragraph{Replication.}
With DeepSeek V3.1, the embedding model and the settings of the original paper, our three runs give test ICs of 4.45, 5.25 and 5.31, a mean of 5.00 against the reported 5.84.

\paragraph{A second market.}
On the S\&P 500 no method beats holding all index members with equal weight (\cref{tab:usframeworks}): the mean rank ICs of AlphaPROBE and the naive loop lie between $-0.84$ and 0.54 (seed pool $-0.04$, \cref{tab:framework}), those of QuantaAlpha and AlphaAgent between 0.33 and 1.35.
A single pool factor has a rank IC of about 1 on the mining period there, below the threshold of 1.5 at which the evaluator admits a factor.
Four papers report ICs of LLM-based methods on this market between $-0.01$ and 7.65, and each concludes that its method carries over (\cref{app:sp500}).

\begin{table}[t]
\caption{AlphaPROBE against the naive loop on CSI300, on the test period and on the period after it (2025-07 to 2026-10): IC ($\times$ 100) of the same pools and predictions, mean over runs, difference and Welch's $t$ over runs, which leaves out the uncertainty from the period (see text).}
\label{tab:later}
\centering
\scriptsize
\setlength{\tabcolsep}{0pt}
\begin{tabular*}{\columnwidth}{@{\extracolsep{\fill}}lcccccccc@{}}
\toprule
 & \multicolumn{4}{c}{Test period} & \multicolumn{4}{c}{After it} \\
Model & Fram. & Naive & Diff. & $t$ & Fram. & Naive & Diff. & $t$ \\
\midrule
DeepSeek V3.1 & 5.10 & 3.32 & $+1.78$ & $+4.0$ & $-1.17$ & $-0.08$ & $-1.09$ & $-1.2$ \\
Haiku 5.5 & 4.49 & 3.43 & $+1.06$ & $+2.8$ & 0.56 & $-0.05$ & $+0.61$ & $+1.4$ \\
Fable 5.2 & 4.82 & 5.89 & $-1.07$ & $-2.7$ & 0.14 & $-2.64$ & $+2.78$ & $+3.1$ \\
Opus 5.5 & 3.80 & 4.63 & $-0.84$ & $-2.1$ & $-0.20$ & $-0.06$ & $-0.15$ & $-0.3$ \\
\midrule
Seed pool & \multicolumn{2}{c}{3.95} & & & \multicolumn{2}{c}{$-1.46$} & & \\
\bottomrule
\end{tabular*}
\end{table}

\paragraph{After the test period.}
The three later Claude models have a training cutoff of June 2026, so our test period is inside their training data, and a model may know which kinds of factor did well in it.
Our price data run to December 2026, so we evaluate the finished pools, without new model calls, on 2025-07 to 2026-10 (322 days); the last 80 days lie after the cutoff (\cref{tab:later}, details in \cref{app:later}).
We find that the order of the test period does not hold there.
No configuration has an IC that differs from zero: the means lie between $-2.64$ and 0.56 (seed pool $-1.46$), every interval over days spans zero, and the level follows the market, negative for all configurations in the first 242 days and positive in the last 80 (\cref{app:later}).
The naive loop with Fable 5.2 falls from the highest IC (5.89) to the lowest ($-2.64$), and AlphaPROBE with the same model is ahead by 2.78 points (interval over days 0.27 to 5.45); for the other three models the difference is within noise.
Three older Claude models, whose training data end by August 2025, do no worse on the first 242 days than the later models, which may have seen them, so on these days we see no sign that having seen a period helps.
The test IC of a run does not predict its later IC (correlation $+0.19$ within configurations, \cref{app:period}).
The pools share a style that paid in one period and not in the next, and the comparisons of RQ1 to RQ4 measure how framework and model change the exposure to it.

\section{AlphaCheck}
\label{sec:toolkit}

\begin{table}[t]
\caption{The eight checks of AlphaCheck in three dimensions, the question each one answers, and the finding of this study from which it is derived (CSI300, IC $\times$ 100).}
\label{tab:checks}
\centering
\scriptsize
\setlength{\tabcolsep}{2pt}
\begin{tabular}{@{}>{\raggedright\arraybackslash}p{0.27\columnwidth}>{\raggedright\arraybackslash}p{0.32\columnwidth}>{\raggedright\arraybackslash}p{0.37\columnwidth}@{}}
\toprule
Check & Question & Finding behind it \\
\midrule
\multicolumn{3}{@{}l}{\emph{Attribution: is the gain from the method?}} \\
C1 Seed reference & Does the search beat its starting pool, scored without a model call? & 11 of 24 CSI300 configurations end below it \\
C2 Matched baseline & Does the gain come from the framework or from the model? & Sign of the framework effect changes with the model \\
C8 Cost & What does a run cost? & Framework 1.4 to 1.7 times the naive loop \\
\midrule
\multicolumn{3}{@{}l}{\emph{Reliability: is it larger than the noise, and does it last?}} \\
C3 Evaluation choices & Does the score depend on an arbitrary evaluation choice? & File order: s.d.\ 0.5 to 0.8 \\
C4 Run spread & Is a difference larger than the noise? & Runs: s.d.\ 0.5 to 1.1; reported gains 0.8 to 1.0 \\
C6 Later period & Does the order last after the test period and the training cutoff? & Best configuration falls to the bottom \\
\midrule
\multicolumn{3}{@{}l}{\emph{Generalization: does the search help outside the mining period?}} \\
C5 Course of the search & Do further calls help out of sample? & Pool after 15 calls as good as after 300 \\
C7 Single factors & Do the factors fit the mining period only? & Rank IC of a factor falls by up to 42\% after the mining period \\
\bottomrule
\end{tabular}
\end{table}

We design AlphaCheck from the findings, not from a list of desirable properties: each of its eight checks is the procedure that produced one of them (\cref{tab:checks}).

\paragraph{How a claim is examined.}
An audit examines one claim: that a method is better than the same model without it.
Its input is the saved output of at least three runs of the method and of a matched baseline, which is the same model with a comparable budget and no framework, together with the seed pool and the periods; the tool makes no model call and needs no change to the code of the method (\cref{app:toolkit}).
We group the eight checks into three dimensions.
\emph{Attribution} asks whether a gain comes from the method, and not from the model, the starting pool or a larger budget.
\emph{Reliability} asks whether the gain is larger than the noise and holds under other evaluation choices and after the test period.
\emph{Generalization} asks whether the search improves the result outside the mining period or only inside it.
The report does not combine the checks into a score.
We suggest that a paper which proposes a mining method report the eight results for its main comparison, and that it claim an improvement only when the difference to the matched baseline exceeds the spread between runs, keeps its sign under another evaluator and keeps it after the test period.
A difference within the spread between runs is not evidence that a method has no effect: it says that the runs at hand do not separate the two sides.
Among the comparisons of this paper, only AlphaPROBE with Haiku 5.5 meets all three with the framework ahead, and its interval over blocks of days still includes zero (\cref{app:evaluators,app:period}).
The checks do not add dimensions of factor quality; each states a condition under which the usual metric of a run can be trusted.
The tool covers price-volume factors on daily bars and relies on the expression engine released with AlphaPROBE for pools given as expressions.

\paragraph{Availability.}
The toolkit, the manifests of our audits, the factor pools of every run, the logs of the model calls and the scripts that build the tables of this paper are available at \url{https://github.com/Sail-Lab-AI/alpha-check}; the price data come from public sources, and the repository contains the scripts that prepare them.

\section{Conclusion}

In this paper, we re-evaluated three LLM-based alpha-mining frameworks against a naive loop that calls the same model with a comparable budget, and asked what the standard evaluation of this area leaves out.
We first showed that the noise of the evaluation is as large as the gains that papers report, and that search after the first 15 calls brings no consistent gain out of sample.
We then found that a framework reliably helps the weaker models, has no stable effect on the stronger ones and even lowers the strongest under the evaluator of AlphaPROBE, and that the best configuration on the test period is near the bottom in the 16 months after it.
A framework may also optimize, but we did not observe a gain from its search that lasts out of sample.
Based on these findings, we built AlphaCheck, a toolkit of eight checks that audits any method from its saved factor pools without a model call.
Moreover, on a public pool that we did not produce, Alpha158, it shows a test IC that moves from 1.56 to 5.03 with the order of the factors alone.
We therefore suggest that a new method be reported with the same model without the framework, repeated runs, a score averaged over factor orders, and a period after the test period.
In future work, we plan to extend AlphaCheck beyond price-volume factors and to further prediction targets.


\clearpage
\appendix
\section{Evaluation and Components in Earlier Papers}
\label{app:components}

\Cref{tab:components} lists, for ten LLM-based alpha-mining papers, which of seven components the method places around the model. RQ4 tests four of them inside the naive loop.

\begin{table*}[t]
\caption{Components that ten LLM-based alpha-mining papers place around the model, read from their method sections. \checkmark: present; $\circ$: partly (for example only as a sentence in the prompt); --: absent; ?: could not be determined. AlphaPareto uses the LLM as an encoder for a reinforcement-learning policy, not as a generator. Columns are ordered by how many papers have the component.}
\label{tab:components}
\centering
\small
\setlength{\tabcolsep}{5pt}
\begin{tabular}{lccccccc}
\toprule
Paper & Diversity & Search & Backtest & Complexity & Several & Hypothesis & Rule for what \\
 & control & memory & feedback & limit & agents & first & to refine \\
\midrule
Alpha-GPT & \checkmark & \checkmark & \checkmark & ? & \checkmark & \checkmark & $\circ$ \\
RD-Agent(Q) & \checkmark & \checkmark & \checkmark & -- & \checkmark & \checkmark & $\circ$ \\
Alpha Jungle & \checkmark & \checkmark & \checkmark & \checkmark & -- & \checkmark & \checkmark \\
AlphaAgent & \checkmark & \checkmark & \checkmark & \checkmark & \checkmark & \checkmark & -- \\
AlphaPROBE & \checkmark & \checkmark & -- & \checkmark & \checkmark & $\circ$ & \checkmark \\
QuantaAlpha & \checkmark & \checkmark & \checkmark & \checkmark & \checkmark & \checkmark & \checkmark \\
CogAlpha & -- & \checkmark & \checkmark & $\circ$ & \checkmark & $\circ$ & \checkmark \\
Hubble & \checkmark & \checkmark & \checkmark & \checkmark & -- & -- & -- \\
AlphaPilot & \checkmark & \checkmark & \checkmark & ? & -- & $\circ$ & -- \\
AlphaPareto & \checkmark & -- & -- & \checkmark & -- & -- & -- \\
\midrule
Papers with \checkmark & 9 & 9 & 8 & 6 & 6 & 5 & 4 \\
\bottomrule
\end{tabular}
\end{table*}

\section{Backtest Assumptions}
\label{app:backtest}

The AlphaPROBE paper states the rule: buy the top 20\% of stocks each trading day, sell after 20 days, long only, round-trip cost 0.1\%.
We add the following assumptions.
Trades happen at the close of the signal day.
Each day's purchase is equal-weighted and held for 20 trading days without rebalancing.
The portfolio is the equal-weighted average of the tranches open on a day.
Half of the cost is charged when a tranche is bought and half when it is sold.
Days on which a stock is suspended count as zero return, and price limits are ignored.
The annualized return is 252 times the mean daily return, the Sharpe ratio uses a zero risk-free rate, and the maximum drawdown is computed on compounded wealth.
Under the same holding rule and without cost, holding all CSI300 members with equal weight returns 0.56\% per year over the test period.

\section{Changes to QuantaAlpha and AlphaAgent}
\label{app:frameworks}

\paragraph{QuantaAlpha.}
We use the official code with the settings of its user guide: 2 directions, 3 evolution loops, 5 rounds and 3 factors per hypothesis.
We change the target from the next-day return to the 20-day return, and we move the in-loop backtest to 2010--2020 (training 2010--2017, validation 2018, test 2019--2020).
The official data script computes the daily return feature by grouping on the date level, so this feature is not a stock's own daily return; we keep this behaviour.
We fixed one defect that rejected every expression starting with a unary minus.
A run makes 109 to 164 calls and returns 25 to 33 factors.

\paragraph{AlphaAgent.}
We use the official code of the paper (branch \texttt{legacy-main}) with the same change of target and of the in-loop data range.
The released code does not contain the step of the paper that selects the best combination of factors across trials, and its library of known factors is empty.
One run in our tables pools the factors of six independent trials of five rounds each, 277 to 389 calls and 81 to 87 factors.

For both frameworks the mined factor values are restricted to CSI300 members and scored by the evaluator of \cref{sec:protocol}.
The evaluator divides by the daily standard deviation of the prediction only above a threshold; we checked that all runs in the tables are above it on every test day.

\paragraph{S\&P 500.}
For the runs on the S\&P 500 we change only the market settings of the in-loop backtest: US price data, index members of the S\&P 500, no daily price limit, and an equal-weight basket of 30 long-lived index members as benchmark, because our data have no index series.
The prompts of both frameworks, which describe the Chinese market, are unchanged.
A run returns 27 to 33 factors with QuantaAlpha and 78 to 89 with AlphaAgent.
The check of the standard deviation above holds for CSI300; on the S\&P 500 it fails for several runs, which is why we report the rank IC there.

\section{S\&P 500}
\label{app:sp500}

We ran the four methods three times per model on the S\&P 500, with the same periods, budget and evaluator as on CSI300 (\cref{tab:usframeworks}).
We report the rank IC, because the Pearson IC of several runs is degenerate on these data (a mean and a standard deviation close to zero).
The combined signals of AlphaPROBE and the naive loop have no predictive power on the test period: the mean rank ICs ($\times$ 100) of the six configurations lie between $-0.84$ and 0.54, and the mean net returns (11.1\% to 13.2\%) are below that of holding all index members with equal weight (14.2\%).
The seed pool, which uses no model calls, has a rank IC of $-0.04$.
On the validation period (2021-01 to 2022-06) the pools of AlphaPROBE have mean rank ICs of $-3.9$ to $-4.5$ with all three models, those of the naive loop $-0.9$, $-2.4$ and $3.1$, and the seed pool has $3.2$: the search of the framework on 2010 to 2020 found signals whose sign reversed afterwards.
Two of the three naive-loop runs with Fable 5.2 give identical predictions from July 2021 on, because the same factors pass the selection of the evaluator in both; the run-to-run spread of this cell is therefore understated.
Our US data lack most delisted stocks, so the returns are biased upwards.

\paragraph{QuantaAlpha and AlphaAgent.}
The two agent frameworks have small positive rank ICs: 17 of their 18 runs are above zero, and the means of the six configurations lie between 0.33 and 1.35, which is 0.3 to 1.6 above the naive loop with the same model in five of six cells.
We do not read this as usable signal.
The mean net returns (12.7\% to 14.1\%) are still below the 14.2\% of equal-weight holding, the 18 runs share one test period and so are not independent evidence that the rank IC differs from zero, and the largest $t$ value in \cref{tab:usframeworks} comes from the small spread of three naive-loop runs.
The order of the models also differs from CSI300: with QuantaAlpha the smallest model has the highest mean.
The prompts of both frameworks were left unchanged and still describe the Chinese market (\cref{app:frameworks}).

\paragraph{The diagnoses on this market.}
We repeated the diagnoses of the main text on the 18 pools of AlphaPROBE and the naive loop and on the seed pool, without model calls.
\emph{Single factors.} On the mining period a pool factor has a mean absolute rank IC ($\times$ 100) of 0.8 to 1.1 (seed pool 0.7), against 2.8 to 5.9 on CSI300, and of 0.5 to 1.1 on the test period (means per configuration).
The evaluator admits a factor when its past rank IC exceeds 1.5 and its rank ICIR 0.15; over the mining period as a whole, between 0 and 7 of the 50 factors of a pool meet both conditions (on CSI300 the mean per configuration is 34 to 50), and 11 of the 18 pools have none.
The search therefore did not find factors of the strength that the selection rule assumes, with either method and any model.
\emph{Order of the factors.} For the same reason the order of the pool file has no effect here: in all 19 pools the 20 random orders give the same rank IC as the saved order, so on no day do more than 15 factors pass.
The order noise of \cref{tab:noise} is a property of pools in which almost every factor passes.
\emph{Course of the search.} The mean test rank IC of the pool after 15, 75, 150, 225 and 300 calls stays between $-1.2$ and 0.5 for every configuration, with no common direction.
\emph{After the test period.} On 2025-07 to 2026-10 (335 days) the seed pool has a rank IC of 1.81, the pools of AlphaPROBE 1.93, 1.79 and 2.68 with Fable 5.2, Haiku 5.5 and Opus 5.5, and those of the naive loop $-0.25$, $-0.85$ and 0.62.
The pools of the framework behave like the seed pool they start from, and those of the naive loop do not.
With three runs per cell and one later period we do not take this as a result of its own; the test IC and the later IC of the 18 runs are uncorrelated ($-0.08$).

\begin{table*}[t]
\caption{S\&P 500, test period: rank IC ($\times$ 100, mean $\pm$ standard deviation over runs), its difference to the naive loop with the same model with Welch's $t$, and net annualized return and Sharpe ratio of the backtest. Holding all index members with equal weight returns 14.2\%; the seed pool has a rank IC of $-0.04$.}
\label{tab:usframeworks}
\centering
\small
\begin{tabular}{llcccccc}
\toprule
Method & Model & Runs & Rank IC & Diff. & $t$ & AR \% & SR \\
\midrule
AlphaPROBE & Haiku 5.5 & 3 & $-0.08 \pm 0.69$ & $+0.18$ & $+0.4$ & 12.49 & 0.74 \\
AlphaPROBE & Fable 5.2 & 3 & $-0.84 \pm 0.42$ & $-0.62$ & $-1.2$ & 11.28 & 0.68 \\
AlphaPROBE & Opus 5.5 & 3 & $0.44 \pm 0.37$ & $-0.11$ & $-0.2$ & 12.81 & 0.77 \\
\midrule
Naive loop & Haiku 5.5 & 3 & $-0.26 \pm 0.13$ & -- & -- & 11.09 & 0.68 \\
Naive loop & Fable 5.2 & 3 & $-0.22 \pm 0.78$ & -- & -- & 13.20 & 0.75 \\
Naive loop & Opus 5.5 & 3 & $0.54 \pm 0.72$ & -- & -- & 12.77 & 0.75 \\
\midrule
QuantaAlpha & Haiku 5.5 & 3 & $1.35 \pm 0.16$ & $+1.61$ & $+13.5$ & 13.76 & 0.80 \\
QuantaAlpha & Fable 5.2 & 3 & $0.98 \pm 0.61$ & $+1.20$ & $+2.1$ & 14.05 & 0.80 \\
QuantaAlpha & Opus 5.5 & 3 & $0.85 \pm 0.27$ & $+0.31$ & $+0.7$ & 13.73 & 0.78 \\
\midrule
AlphaAgent & Haiku 5.5 & 3 & $0.33 \pm 0.65$ & $+0.59$ & $+1.5$ & 13.29 & 0.78 \\
AlphaAgent & Fable 5.2 & 3 & $1.00 \pm 0.43$ & $+1.22$ & $+2.4$ & 13.79 & 0.80 \\
AlphaAgent & Opus 5.5 & 3 & $0.42 \pm 0.19$ & $-0.12$ & $-0.3$ & 12.72 & 0.75 \\
\bottomrule
\end{tabular}
\end{table*}

\paragraph{Published results on this market.}
\Cref{tab:uspublished} lists what four papers report on the S\&P 500.
The reported ICs of LLM-based methods range from $-0.01$ to 2.17, and the highest value in any table is 7.65.
The settings differ in label, test period and data source, so the rows cannot be compared directly with each other or with ours.
Two observations do not depend on these differences.
First, the same method gets very different values in different papers: AlphaAgent reports an IC of 0.56 for itself, the best in its table, and AlphaPareto reports $-0.01$ for AlphaAgent.
Second, AlphaPareto uses our label and a test year that lies inside our test period; on that year (2024-07 to 2025-06) our six configurations have mean rank ICs between $-3.3$ and $2.4$, and the seed pool has 1.9, while AlphaPareto reports an IC of 3.92 for the fixed Alpha158 factors and 7.65 for its own method.
Its data source and factor combination differ from ours, so this is a disagreement that we cannot resolve, not a failed replication.
All four papers conclude that their method carries over to the US market; with three runs per configuration, our results do not support the same conclusion for any of the three frameworks. For AlphaAgent our mean rank ICs (0.33 to 1.00) are of the size of the IC it reports (0.56), with a different label and period.

\begin{table*}[t]
\caption{Published test results on the S\&P 500 (IC $\times$ 100), as stated in each paper; the last row gives our own runs, for comparison. AR for AlphaAgent is the annualized excess return.}
\label{tab:uspublished}
\centering
\scriptsize
\begin{tabular}{lllll}
\toprule
Paper & Label & Test period & Own method & Other rows of the same table \\
\midrule
AlphaAgent \citep{tang2025alphaagent} & 1 day & 2021-01 to 2024-12 & IC 0.56, AR 8.74\% & RD-Agent 0.19 \\
Alpha Jungle \citep{shi2025alphajungle} & 10 days & 2016-01 to 2020-10 & IC 0.97 to 1.32 & CoT 0.14 to 1.16, AlphaGen 0.94 to 1.26 \\
CogAlpha \citep{liu2026cogalpha} & 10 days & 2016-01 to 2020-12 & IC 2.17 & Linear 0.31, XGBoost $-0.20$ \\
AlphaPareto \citep{zhao2026alphapareto} & 20 days & 2024-07 to 2025-06 & IC 7.65 & AlphaAgent $-0.01$, Alpha158 3.92 \\
\midrule
This study: four methods (3 runs per cell) & 20 days & 2022-07 to 2025-06 & rank IC $-0.84$ to 1.35 & seed pool $-0.04$ \\
\bottomrule
\end{tabular}
\end{table*}

\section{Noise of the Evaluation}

\Cref{tab:noise} gives the numbers behind \cref{fig:teaser}(d): for each configuration, how much the test IC changes when only the order of the factors in the pool file changes, and how much it changes between runs.

\begin{table}[t]
\caption{Variation of the test IC on CSI300 (IC $\times$ 100). Order: standard deviation over 20 random factor orders of one pool, averaged over pools. Run: standard deviation over runs, in the saved order and for the shuffled IC.}
\label{tab:noise}
\centering
\small
\setlength{\tabcolsep}{4pt}
\begin{tabular}{llccc}
\toprule
 & & & \multicolumn{2}{c}{Run} \\
Method & Model & Order & Saved & Shuffled \\
\midrule
AlphaPROBE & DeepSeek V3.1 & 0.65 & 0.48 & 0.24 \\
AlphaPROBE & Haiku 5.5 & 0.75 & 0.87 & 0.54 \\
AlphaPROBE & Fable 5.2 & 0.63 & 0.59 & 0.43 \\
AlphaPROBE & Opus 5.5 & 0.69 & 0.93 & 0.47 \\
Naive loop & DeepSeek V3.1 & 0.50 & 0.75 & 0.16 \\
Naive loop & Haiku 5.5 & 0.50 & 0.66 & 0.53 \\
Naive loop & Fable 5.2 & 0.82 & 1.09 & 0.69 \\
Naive loop & Opus 5.5 & 0.63 & 0.68 & 0.45 \\
\bottomrule
\end{tabular}
\end{table}

\section{Test IC Along the Search}

\paragraph{Several short searches against one long search.}
In addition to the course of single searches in \cref{fig:trajectory}, we compare, at a similar number of model calls, one search of 300 calls with the merged pools of all runs of a configuration, each stopped early (after 30 to 90 calls, 240 to 300 calls in total; duplicates removed, no further selection).
The merged pool is evaluated like any other pool, with the mean test IC over 40 random orders, and compared with the mean of the single searches of 300 calls under the same measure.
With the naive loop the merged pool reaches 3.44, 3.44, 5.55 and 4.78 for DeepSeek V3.1, Haiku 5.5, Fable 5.2 and Opus 5.5, against 3.18, 3.48, 5.46 and 4.63: the differences ($+0.26$, $-0.04$, $+0.09$, $+0.15$) are within the spread between runs for the three Claude models (0.45 to 0.69).
With AlphaPROBE it reaches 4.80, 4.72, 5.42 and 4.61, against 4.91, 4.51, 4.79 and 4.01.
For the two weaker models the differences ($-0.11$, $+0.21$) are again small, but for Fable 5.2 and Opus 5.5 the merged short searches are 0.63 and 0.60 higher than one long search, with 240 instead of 300 calls; the spread between runs is 0.43 and 0.47.
This agrees with \cref{fig:trajectory}: with the strong models the later iterations of the framework lower the test IC, so stopping early and using the budget for more starts loses nothing.
There is one merged pool per configuration, and it holds 120 to 280 factors instead of 50, so we report this as an observation and not as a method.

\section{After the Test Period}
\label{app:later}

All pools of AlphaPROBE and of the naive loop on CSI300 were evaluated again with the test window extended to 2026-10-28, the last day for which our data hold the 20-day return and the look-ahead that the loader needs.
The evaluator, the factor selection and the expanding regression are unchanged, so the predictions on the original test period are the same as before.
IC here is the mean daily correlation between the prediction and the raw 20-day return over the index members, computed from the saved predictions; on the test period it differs from \cref{tab:main} by at most 0.1.
\Cref{tab:later} pools the 242 days from 2025-07 to 2026-06, which lie before the training cutoff of the Claude models, and the 80 days from 2026-07 to 2026-10-28, which lie after it.
Taken separately, the IC of AlphaPROBE and of the naive loop is $-3.05$ and $-5.37$ for Fable 5.2 on the first part and 9.79 and 5.61 on the second; for Haiku 5.5 it is $-2.58$ and $-2.81$, then 10.04 and 8.31; for Opus 5.5 $-3.30$ and $-3.91$, then 9.18 and 11.60; for DeepSeek V3.1 $-3.51$ and $-2.79$, then 5.89 and 8.11.
The seed pool has $-4.34$ and 7.25.
On the first part every configuration has a negative IC, and on the second all but one have an IC above that of the test period: the level is set by the period, and only differences within a period can be read.
The 80 days after the cutoff hold four non-overlapping 20-day returns, so the differences there are not reliable on their own.
We do not know the training cutoff of DeepSeek V3.1.

\paragraph{Single factors.}
The concern about leakage starts from one observation: the single factors of the naive loop with Fable 5.2 have a higher rank IC on the test period than on the mining period.
With the sign of each factor taken from the mining period, their mean rank IC ($\times$ 100) is 2.76 on the mining period and 4.23 on the test period; in every other mined configuration it falls (for example from 5.34 to 3.20 for the naive loop with Haiku 5.5 and from 2.82 to 2.70 for AlphaPROBE with Fable 5.2).
The seed pool, which no model wrote, shows the same rise (1.37 to 2.31).
On the following year these two are also the most negative ($-1.58$ and $-1.33$; the other configurations lie between $-0.45$ and 1.04).
A rise from the mining period to the test period therefore also occurs without a model, and it goes with a fall afterwards.

\section{The Main Comparisons as a Figure}
\label{app:resultsfig}

\begin{figure*}[t]
\centering
\includegraphics[width=\textwidth]{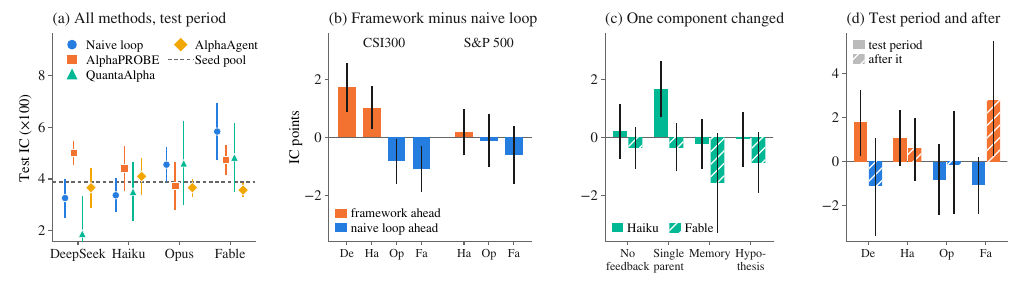}
\Description{Four plots of the main comparisons.}
\caption{Results (IC $\times$ 100). (a) Test IC of every method and model on CSI300, mean and standard deviation over runs. (b) AlphaPROBE minus the naive loop with the same model on CSI300 and on the S\&P 500 (rank IC); whiskers: 1.96 standard errors over runs. (c) The naive loop with one component changed, minus the unchanged loop. (d) AlphaPROBE minus the naive loop on the CSI300 test period and on the 16 months after it; whiskers: 95\% bootstrap intervals over blocks of days. De, Ha, Op, Fa: DeepSeek V3.1, Haiku 5.5, Opus 5.5, Fable 5.2. }
\label{fig:results}
\end{figure*}

\Cref{fig:results} draws the comparisons of \cref{tab:main,tab:framework,tab:componentresults,tab:later}, with intervals over days for the last one.

\section{Uncertainty from the Period}
\label{app:period}

The standard deviations and $t$ values in our tables are taken over runs.
They measure the randomness of the search and not that of the period: all runs of a table share the same days.
For the period we use the daily IC of every CSI300 run of AlphaPROBE and the naive loop, average it over the runs of a configuration, and resample blocks of 40 trading days with replacement (5{,}000 samples; the 20-day returns of neighbouring days overlap).
Differences between configurations are taken day by day before resampling.

\emph{Levels.} On the test period the interval of the IC of a single configuration is about $\pm 5$ points wide (for example 5.89, $[1.27, 10.04]$, for the naive loop with Fable 5.2, and 3.43, $[-1.63, 8.16]$, with Haiku 5.5); on the later period every interval spans zero.
\emph{Framework minus naive loop, test period.} DeepSeek V3.1 $+1.78$ $[0.26, 3.26]$, Haiku 5.5 $+1.06$ $[-0.20, 2.32]$, Fable 5.2 $-1.07$ $[-2.36, 0.21]$, Opus 5.5 $-0.84$ $[-2.40, 0.80]$.
The mean effect for the first two minus that for the last two is $+2.38$ $[0.84, 3.88]$.
\emph{After the test period.} $-1.09$ $[-3.36, 1.09]$, $+0.61$ $[-0.86, 2.00]$, $+2.78$ $[0.27, 5.45]$ and $-0.15$ $[-2.36, 2.31]$; the same contrast between weaker and stronger models is $-1.56$ $[-4.05, 0.85]$.
\emph{Range between the four models} (highest minus lowest configuration mean), naive loop minus framework: $+1.27$ $[-1.27, 3.02]$ on the test period and $+0.86$ $[-1.42, 4.11]$ after it.
\emph{Single parent, Haiku 5.5, minus the unchanged naive loop:} $+1.71$ $[0.10, 3.24]$ on the test period and $+0.02$ $[-2.51, 2.28]$ after it.

\emph{Spread between models, tested.} Let the dispersion of a method be the between-model standard deviation of its configuration means, that is the variance of the means minus the mean sampling variance of a mean, floored at zero.
\Cref{tab:compression} gives it for the naive loop and for the framework with the difference, and one-sided bootstrap $p$ values when the runs of each configuration are resampled, and when runs and blocks of days are resampled together.
Against the randomness of the search the reduction is clear on the CSI300 test period and, with three or seven models, after it ($p = 0.10$ with four); with the period resampled as well it is not, and on the S\&P 500 test period, where no configuration has predictive power, the point estimate has the other sign.
Leaving out one model at a time shows on which model the result rests. Among the seven models of \cref{app:more} on the test period, the difference stays between 0.43 and 1.03 ($p \le 0.013$ over runs) when any model other than Fable 5.2 is left out, and falls to 0.26 (0.64 against 0.37, $p = 0.15$) without Fable 5.2; after the test period it is 0.74 to 1.19 without one of the others and $-0.26$ (0.24 against 0.50) without Fable 5.2.
The reduction is thus mainly one model: the naive loop with Fable 5.2 is the best of these configurations on the test period and the worst after it, and the framework brings it back to the others in both.

\begin{table*}[t]
\caption{Between-model standard deviation of the IC ($\times$ 100; rank IC for the S\&P 500) in the naive loop and in a framework, their difference, and one-sided bootstrap $p$ values for a difference of zero or less (2{,}000 samples).}
\label{tab:compression}
\centering
\small
\begin{tabular}{lllccccc}
\toprule
Pool & Period & Framework, models & Naive & Fram. & Diff. & $p$ (runs) & $p$ (runs and days) \\
\midrule
CSI300 & Test & AlphaPROBE, 4 & 1.17 & 0.48 & 0.69 & 0.003 & 0.17 \\
CSI300 & After & AlphaPROBE, 4 & 1.24 & 0.36 & 0.88 & 0.10 & 0.24 \\
CSI300 & Test & AlphaPROBE, 3 Claude & 1.20 & 0.44 & 0.77 & 0.003 & 0.12 \\
CSI300 & After & AlphaPROBE, 3 Claude & 1.46 & 0.00 & 1.46 & 0.006 & 0.15 \\
CSI300 & Test & AlphaAgent, 3 Claude & 1.20 & 0.14 & 1.06 & 0.001 & 0.08 \\
CSI300 & Test & QuantaAlpha, 3 Claude & 1.20 & 0.00 & 1.20 & 0.14 & 0.34 \\
S\&P 500 & Test & AlphaPROBE, 3 Claude & 0.25 & 0.52 & $-0.27$ & 0.79 & 0.49 \\
S\&P 500 & After & AlphaPROBE, 3 Claude & 0.00 & 0.00 & 0.00 & 0.47 & 0.52 \\
\bottomrule
\end{tabular}
\end{table*}

\emph{Correlation over runs.} Between the test IC and the IC of the 16 months after it the correlation over the 60 runs is $-0.25$; with the mean of each configuration removed it is $+0.19$, and without the ten runs of the naive loop with Fable 5.2 it is $+0.11$.
With the following year alone (2025-07 to 2026-06) the three values are $-0.48$, $-0.23$ and $-0.26$.
The negative value over all runs is produced by differences between configurations, mainly by one of them.

\section{Older Models and Further Evaluations After the Test Period}
\label{app:more}

\begin{table}[t]
\caption{Three older Claude models next to the four models of the main text, CSI300, IC $\times$ 100: naive loop (N), AlphaPROBE (P) and their difference on the test period and on the 16 months after it. Three runs per configuration for the older models; $t$ over runs.}
\label{tab:older}
\centering
\small
\setlength{\tabcolsep}{3pt}
\begin{tabular}{lrrrrrr}
\toprule
 & \multicolumn{3}{c}{Test period} & \multicolumn{3}{c}{After it} \\
\cmidrule(lr){2-4} \cmidrule(lr){5-7}
Model & N & P & P $-$ N ($t$) & N & P & P $-$ N ($t$) \\
\midrule
Haiku 4.5 & 2.91 & 4.65 & $+1.74$ (2.9) & 0.83 & 0.75 & $-0.08$ ($-0.1$) \\
Opus 4.5 & 4.61 & 5.27 & $+0.66$ (1.1) & 0.77 & 0.63 & $-0.14$ ($-0.2$) \\
Opus 4.6 & 4.20 & 4.84 & $+0.64$ (1.1) & $-0.24$ & 0.14 & $+0.38$ (0.6) \\
\midrule
DeepSeek V3.1 & 3.32 & 5.10 & $+1.78$ (4.0) & $-0.08$ & $-1.17$ & $-1.09$ ($-1.2$) \\
Haiku 5.5 & 3.43 & 4.49 & $+1.06$ (2.8) & $-0.05$ & 0.56 & $+0.61$ (1.4) \\
Opus 5.5 & 4.63 & 3.80 & $-0.84$ ($-2.1$) & $-0.06$ & $-0.20$ & $-0.15$ ($-0.3$) \\
Fable 5.2 & 5.89 & 4.82 & $-1.07$ ($-2.7$) & $-2.64$ & 0.14 & $+2.78$ (3.1) \\
\bottomrule
\end{tabular}
\end{table}

\paragraph{Three older models.}
We ran AlphaPROBE and the naive loop with Claude Haiku 4.5, Opus 4.5 and Opus 4.6, three runs each, in the setting of the main text (\cref{tab:older}; the IC is computed from prices of the index members as in \cref{tab:later}).
Their training data end by August 2025, so the period after the test period lies almost wholly after their cutoff, while the test period does not.
On the test period AlphaPROBE is ahead of the naive loop for all three; among seven models it is behind only for the two latest and strongest.
After the test period the differences are within noise for all three.
On the first 242 days of the later period, which the three later models may have seen and the older ones have not, the naive loop has an IC of $-2.25$, $-3.59$ and $-4.27$ with the older models and of $-2.81$ (Haiku 5.5), $-3.91$ (Opus 5.5) and $-5.37$ (Fable 5.2) with the later ones.
The between-model standard deviation over the seven models, corrected for run noise, is 0.96 in the naive loop and 0.33 in AlphaPROBE on the test period ($p = 0.001$ over runs, 0.17 with days) and 1.08 and 0.34 after it ($p = 0.04$ and 0.29).

\paragraph{The course of the search after the test period.}
We evaluated the 240 pools saved along the search on the later period.
Over the 60 runs the IC of the final pool minus that of the pool after 15 calls is $+0.08$ points ($t = 0.3$; on the test period $-0.14$, $t = -1.0$).
The configurations differ: the naive loop with Fable 5.2 loses 2.24 points during its search ($t = -4.3$) and the one with Opus 5.5 gains 1.36 ($t = 3.9$).

\paragraph{Components after the test period.}
For Fable 5.2, the naive loop with a single parent, with memory and with a hypothesis has a later IC that is higher than that of the unchanged loop by 2.32, 2.25 and 2.52 points ($t$ from 2.5 to 5.7, three runs each), and the loop without feedback by 0.67 ($t = 1.1$); AlphaPROBE is higher by 2.78.
For Haiku 5.5 the differences are $+0.02$, $+0.49$ and $+0.90$, and $-0.20$ without feedback.
On the test period every one of these changes left the result of Fable 5.2 equal or lower (\cref{tab:componentresults}).

\paragraph{Linearly dependent factors in the evaluator.}
In 10 of the 18 CSI300 runs of QuantaAlpha and AlphaAgent with the Claude models, the factors selected on a day are linearly dependent on most days; one QuantaAlpha pool, for example, holds a factor together with its negative.
The least-squares problem of the combination then has no unique solution, and we take the minimum-norm one, computed in double precision from the Gram matrix scaled to unit diagonal, with eigenvalues below $10^{-10}$ of the largest dropped.
Days without dependent factors are evaluated exactly as by the code of AlphaPROBE; no run of AlphaPROBE or the naive loop and no run on the S\&P 500 has a day with dependent factors.

\paragraph{QuantaAlpha and AlphaAgent after the test period.}
The saved factor values of these two frameworks end with the test period, so we recomputed each expression up to October 2026 with the framework's own parser; 95\% of the 1054 factors reproduce the saved values, the rest keep approximate values, and four have none.
The later IC is $-1.41$, $-3.25$ and $-2.64$ for QuantaAlpha (Fable 5.2, Haiku 5.5, Opus 5.5) and 0.49, $-0.86$ and $-1.28$ for AlphaAgent.
As for the other methods, every configuration is negative on the first 242 days and positive on the last 80.

\section{Other Evaluators and an Outside Pool}
\label{app:evaluators}

\paragraph{A second evaluator.}
To test whether our results depend on the evaluator of AlphaPROBE, we scored all 126 final pools of CSI300 again with the two other evaluators, the ranked selection and IC weights, without a model call.
The spread between runs of one configuration remains: its median over the 30 configurations is 0.76 points under the evaluator of \cref{sec:protocol}, 0.65 under the ranked selection and 0.55 under IC weights.
The spread from the file order does not remain, because neither of the two has a rule that depends on position.
The evaluator itself is a further source: the same pool receives scores that differ by 0.62 points (standard deviation over the three evaluators, mean over pools), and the configuration in first place changes with the evaluator, although the rank correlations of the 30 configuration means are 0.80 to 0.88.
The difference between AlphaPROBE and the naive loop is positive under all three for DeepSeek V3.1 ($+1.74$, $+2.32$, $+2.59$) and Haiku 5.5 ($+1.04$, $+1.61$, $+1.92$), and it is never positive but of unstable size for Fable 5.2 ($-1.10$, $0.00$, $-1.75$) and Opus 5.5 ($-0.82$, $-0.01$, $-0.18$).
AlphaAgent with Fable 5.2 and Opus 5.5 is below the naive loop under all three (by 2.0 to 4.2 and 0.9 to 1.7 points), and QuantaAlpha is clearly above it with no model under any of them.
We conclude that the noise between runs is a property of the search and the noise from the file order a property of one evaluator, and that the choice of the evaluator is a third source of variation, which a single score does not show.

\paragraph{An outside pool.}
As a test on input that is not ours, we audit Alpha158, the hand-designed set of 158 factors of Qlib \citep{yang2020qlib} that mining papers use as a baseline, entered as factor values.
With one pool and no baseline, the checks C2 and C4 are reported as not run.
About 37 of the factors pass the thresholds of the evaluator on a day, and 15 are used.
In the order of the file the test IC is 1.56, below the seed pool (3.89); over 20 random orders it is 3.78 on average and ranges from 2.56 to 5.03 (C3); after the test period it is $-5.78$ (seed pool $-1.46$, C6).
The file order is below all 20 random orders because of which factors it selects: 14 variants of price level and trend from the first third of the file (MIN5 to MIN60, MA30, ROC20 and others), which correlate at 0.52, and none of the price-volume correlations further down.
Singly these factors are not weaker than the other passing ones (rank IC on the test period 5.98 against 3.74, C7).
So under this evaluator the score of a pool we did not produce moves by more than three points with the order of its file, not with the quality of its factors; the single score does not show this, and the checks report it.

\section{Toolkit}
\label{app:toolkit}

\begin{figure}[t]
\centering
\includegraphics[width=\columnwidth]{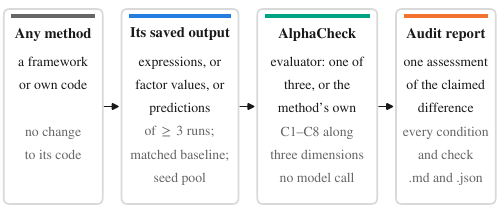}
\Description{Four boxes from left to right: any method, its saved output, AlphaCheck, audit report.}
\caption{How a method enters AlphaCheck. The tool reads saved output, makes no model call and needs no change to the code of the method.}
\label{fig:pipeline}
\end{figure}

The tool reads one of three forms of saved output (\cref{fig:pipeline}): a pool of expressions; for methods that write code, the factor values per day and stock, the form in which we scored QuantaAlpha and AlphaAgent; or, for methods with their own combination model, the predictions per day and stock.
A manifest names the runs of the method and of the baseline, the seed pool, the market, the periods and the evaluator.
We use three evaluators in this paper: the evaluator of \cref{sec:protocol}; the same regression on the 15 passing factors with the highest past rank ICIR, which does not depend on the file order; and a sum of all factors weighted by their past IC.

The toolkit has two commands.
\texttt{score} evaluates one pool, given as expressions or as factor values, and returns the IC, the rank IC, the order statistics and the backtest.
\texttt{audit} reads a manifest and writes the report with the checks of \cref{tab:checks}.
C3 is run whenever more than 15 factors pass the selection on some test day, also for factor values; C5 needs saved pools, C6 price data and, for factor values, values that cover the later period, and C8 a log of the model calls and the prices per token.

We ran 13 audits, each of one method and model against its matched naive loop (ten on CSI300 and three on the S\&P 500), and compared each report with the scripts that produced our tables.
For AlphaPROBE and the naive loop with the four models on CSI300 (60 final pools, 240 pools along the search, the seed pool), the differences between framework and naive loop and their $t$ values are those of \cref{tab:framework} ($+1.74$, $+1.04$, $-1.10$, $-0.82$), the 40 cells of \cref{fig:trajectory} agree within 0.01 points, and the statistics of the pools and the cost are identical.
For QuantaAlpha and AlphaAgent, given as factor values, the test IC of each of the 18 runs with the Claude models equals that of our evaluator (largest difference $4 \times 10^{-6}$ points), and so do the means and the differences to the naive loop.
On the S\&P 500 the tool reproduces the rank IC, the differences and the $t$ values of AlphaPROBE and the naive loop in \cref{tab:usframeworks} ($+0.18$, $-0.62$, $-0.11$).
All entries of \cref{tab:later} are reproduced as well.
The shuffled IC is a mean over 20 random orders and agrees within the sampling error of these orders.
One audit of a CSI300 configuration takes 40 to 85 minutes on one GPU; results of single pools are cached, so an interrupted audit resumes.

\section{Cost}
\label{app:cost}

\Cref{tab:cost} gives the calls, the tokens and the cost of one run, taken from the usage that the API returned for every call.
The cost uses the list prices per million input and output tokens at the time of the runs: 0.10 and 0.50 US dollars for Haiku 5.5, 4 and 20 for Opus 5.5, and 8 and 40 for Fable 5.2.
We give no cost for the DeepSeek models, whose calls went through another provider.
The numbers leave out the local embedding model of AlphaPROBE and QuantaAlpha and the computation of factor values.

\begin{table*}[t]
\caption{Calls, tokens (millions) and cost (US dollars, list price) of one run on CSI300, mean over runs, with the test IC ($\times$ 100) of \cref{tab:main,tab:componentresults}.}
\label{tab:cost}
\centering
\small
\begin{tabular}{llcccccc}
\toprule
Method & Model & Runs & Calls & Input & Output & Cost & Test IC \\
\midrule
AlphaPROBE & DeepSeek V3.1 & 3 & 300 & 0.66 & 0.14 & -- & 5.00 \\
AlphaPROBE & Haiku 5.5 & 8 & 300 & 0.98 & 0.62 & 0.41 & 4.41 \\
AlphaPROBE & Fable 5.2 & 8 & 300 & 1.03 & 0.72 & 36.88 & 4.73 \\
AlphaPROBE & Opus 5.5 & 8 & 300 & 1.01 & 0.30 & 9.96 & 3.73 \\
\midrule
Naive loop & DeepSeek V3.1 & 5 & 300 & 0.53 & 0.09 & -- & 3.27 \\
Naive loop & Haiku 5.5 & 9 & 300 & 0.73 & 0.35 & 0.25 & 3.37 \\
Naive loop & Fable 5.2 & 10 & 300 & 0.75 & 0.39 & 21.49 & 5.83 \\
Naive loop & Opus 5.5 & 9 & 298 & 0.79 & 0.19 & 6.93 & 4.55 \\
\quad single parent & Haiku 5.5 & 3 & 298 & 0.57 & 0.45 & 0.28 & 5.05 \\
\quad single parent & Fable 5.2 & 3 & 300 & 0.58 & 0.48 & 23.94 & 5.49 \\
\midrule
QuantaAlpha & Haiku 5.5 & 3 & 137 & 0.64 & 0.18 & 0.15 & 3.52 \\
QuantaAlpha & Fable 5.2 & 3 & 114 & 0.51 & 0.18 & 11.20 & 4.83 \\
QuantaAlpha & Opus 5.5 & 3 & 114 & 0.52 & 0.11 & 4.34 & 4.61 \\
\midrule
AlphaAgent & Haiku 5.5 & 3 & 355 & 1.92 & 0.54 & 0.46 & 4.10 \\
AlphaAgent & Fable 5.2 & 3 & 288 & 1.68 & 0.39 & 29.14 & 3.57 \\
AlphaAgent & Opus 5.5 & 3 & 340 & 2.07 & 0.35 & 15.19 & 3.67 \\
\bottomrule
\end{tabular}
\end{table*}

\paragraph{Equal calls are not equal cost.}
With about 300 calls in both, an AlphaPROBE run uses 1.3 to 1.4 times the input tokens and 1.6 to 1.9 times the output tokens of a naive-loop run with the same Claude model, and costs 1.4 to 1.7 times as much.
AlphaAgent reads the most input (1.7 to 2.1 million tokens) and costs 1.4 to 2.2 times a naive-loop run.
QuantaAlpha makes 114 to 137 calls on average, depending on the model, and costs 50 to 65\% as much.
The comparison at equal calls therefore favours the frameworks in tokens, not the naive loop.

\paragraph{Cost against result.}
With Fable 5.2, AlphaPROBE costs 37 dollars per run for a test IC of 4.73 and the naive loop 21 dollars for 5.83: on the test period the framework costs more and gives less, and after it the order of the two is reversed (\cref{tab:later}).
The price of the model matters far more than the framework: a naive-loop run with Fable 5.2 costs about 85 times one with Haiku 5.5.
The cheapest configuration at the level of the frameworks is the naive loop with Haiku 5.5 and a single random parent, 0.28 dollars per run for a test IC of 5.05 (three runs), against 0.41 dollars and 4.41 for AlphaPROBE with the same model.

\section{Per-Run Results}
\label{app:runs}

The tables of the main text give means over runs. \Cref{tab:perrun} lists the test IC of every run that enters them, in the saved order of the pool and as the mean over random orders.

\begin{table*}[t]
\caption{Test IC ($\times$ 100) of each run, in the saved order and shuffled.}
\label{tab:perrun}
\centering
\scriptsize
\begin{tabular}{llll}
\toprule
Pool & Configuration & Saved order & Shuffled \\
\midrule
CSI300 & AlphaPROBE, DeepSeek V3.1 & 4.45, 5.25, 5.31 & 5.15, 4.92, 4.67 \\
CSI300 & AlphaPROBE, Haiku 5.5 & 5.94, 5.37, 4.22, 3.19, 4.30, 4.26, 3.79, 4.21 & 5.06, 5.60, 4.22, 4.27, 4.19, 3.99, 4.52, 4.26 \\
CSI300 & AlphaPROBE, Fable 5.2 & 4.89, 4.26, 4.13, 5.90, 5.06, 4.42, 4.26, 4.95 & 5.27, 5.25, 4.35, 5.32, 4.41, 4.44, 4.78, 4.46 \\
CSI300 & AlphaPROBE, Opus 5.5 & 3.48, 3.59, 3.84, 5.41, 2.36, 4.23, 2.83, 4.10 & 4.15, 3.67, 3.30, 4.82, 3.69, 4.25, 3.88, 4.29 \\
CSI300 & Naive loop, DeepSeek V3.1 & 3.73, 3.90, 3.65, 2.96, 2.09 & 3.40, 3.18, 3.25, 3.06, 3.01 \\
CSI300 & Naive loop, Haiku 5.5 & 3.92, 2.66, 2.79, 4.05, 3.48, 4.07, 3.72, 2.27, 3.39 & 3.41, 3.03, 3.72, 3.71, 3.57, 3.50, 4.56, 2.70, 3.15 \\
CSI300 & Naive loop, Fable 5.2 & 5.92, 7.27, 7.28, 4.75, 7.19, 5.60, 4.29, 5.65, 4.98, 5.36 & 5.90, 5.88, 6.23, 5.15, 5.32, 6.45, 4.66, 5.49, 5.25, 4.23 \\
CSI300 & Naive loop, Opus 5.5 & 3.27, 4.35, 4.99, 4.54, 4.53, 5.62, 5.08, 4.70, 3.89 & 4.49, 4.32, 4.73, 4.96, 4.50, 4.48, 5.17, 5.22, 3.81 \\
CSI300 & No feedback, Haiku 5.5 & 2.78, 4.25, 3.75 & 4.09, 4.23, 3.94 \\
CSI300 & No feedback, Fable 5.2 & 5.20, 5.55, 5.66 & 5.03, 5.00, 5.19 \\
CSI300 & Single parent, Haiku 5.5 & 5.09, 5.82, 4.25 & 5.61, 5.34, 5.39 \\
CSI300 & Single parent, Fable 5.2 & 5.50, 5.92, 5.04 & 5.24, 5.69, 4.82 \\
CSI300 & Memory, Haiku 5.5 & 2.42, 3.37, 3.68 & 3.29, 2.99, 3.24 \\
CSI300 & Memory, Fable 5.2 & 2.67, 5.35, 4.78 & 4.46, 4.70, 5.18 \\
CSI300 & Hypothesis first, Haiku 5.5 & 3.57, 3.89, 2.47 & 4.03, 3.65, 3.52 \\
CSI300 & Hypothesis first, Fable 5.2 & 4.17, 5.17, 5.56 & 4.64, 5.61, 5.52 \\
CSI300 & QuantaAlpha, Haiku 5.5 & 4.10, 4.25, 2.20 & -- \\
CSI300 & QuantaAlpha, Fable 5.2 & 6.28, 4.56, 3.66 & -- \\
CSI300 & QuantaAlpha, Opus 5.5 & 3.68, 6.48, 3.66 & -- \\
CSI300 & AlphaAgent, Haiku 5.5 & 4.85, 4.00, 3.45 & -- \\
CSI300 & AlphaAgent, Fable 5.2 & 3.86, 3.46, 3.39 & -- \\
CSI300 & AlphaAgent, Opus 5.5 & 3.39, 3.55, 4.06 & -- \\
\bottomrule
\end{tabular}
\end{table*}

\section{Ethical Use of Data and Use of AI Tools}
\label{app:ethics}

The data are daily prices and volumes of listed stocks from public sources; they contain no information about persons.
The mined factors are not investment advice, and the backtests ignore market impact and several trading constraints.
The methods under study are LLM systems, and the models named in \cref{sec:protocol} were used as the objects of the experiments.
In addition, an AI coding assistant was used to write and run the experiment and evaluation code and to draft parts of the text.
The authors checked the code, the results and the text and are responsible for the content.

\end{document}